\pdfoutput=1
\documentclass[applsci,article,submit,moreauthors]{Definitions/mdpi}
\let\linenumbers\relax 
\firstpage{1}
\pubvolume{1}
\issuenum{1}
\articlenumber{0}
\pubyear{2026}
\copyrightyear{2026}

\Title{Hierarchical CNNs for Imbalanced Galaxy Morphology Classification in SDSS Images}

\Author{Clara Valle *, Carlos Dafonte, Manuel G. Penedo  and Minia Manteiga}

\AuthorNames{Clara Valle, Carlos Dafonte, Manuel G. Penedo and Minia Manteiga}

\address[1]{%
Universidade da Coru\~na (UDC), Department of Computer Science and Information Technologies, Campus de Elvi\~na s/n, 15071, A Coru\~na, Galiza, Spain;  dafonte@udc.es (C.D.);
 manuel.gpenedo@udc.es (M.G.P.); minia.manteiga@udc.es (M.M.)}

\corres{Correspondence: clara.valle@udc.es}

\abstract{Studies on SDSS galaxy classification have explored multiple image classification strategies, such as different CNN-based approaches, with increasing levels of detail. However, research in astronomy using CNNs faces several limitations, including a frequent reliance on large pretrained architectures, which require substantial computational resources. In addition, these models tend to achieve extremely low accuracy for similar and underrepresented classes, such as cigar-shaped and edge-on galaxies, which negatively impacts overall model performance. To address these challenges, we propose a hierarchical CNN framework structurally aligned with the data distribution of the Galaxy Zoo 2 (GZ2) dataset. First, a discriminator model predicts the most general morphology, which is then used to determine more detailed classes through two specialized submodels. On the five-class GZ2 task, the framework reaches 96.4\% overall accuracy and an F1 score of 0.93 for the underrepresented cigar-shaped class. It outperforms a flat CNN of equal capacity (94.0\% and 0.87) and is competitive with a retrained pretrained hierarchical model (97.1\% and 0.92), with 2.6 times fewer operations and CPU or GPU training. While developed for galaxy morphology classification, the proposed hierarchical framework (discriminator + specialized models) could be applicable to other image classification problems with a similar hierarchical label structure, although this has not been tested here.}


\begin{document}

\section{Introduction}\label{sec:intro}

\begin{figure}[H]
 \hspace{-18pt}   \includegraphics[width=0.8\linewidth]{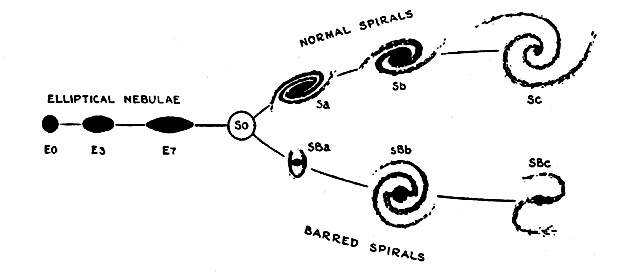}
    \caption{Hubble's original tuning fork diagram.\label{fig:hubblesfork}}
\end{figure}

Since Edwin Hubble's 1924 discovery of the Andromeda Galaxy (M31), the study of galaxies has become a central focus in modern astronomy. The discovery of M31, along with the realization that the universe contains many other galaxies, led to the development of the Hubble Sequence (Figure~\ref{fig:hubblesfork}) \citep{Hubble1936}, a morphological classification system that organizes galaxies based on their visual appearance.

The shape and structure of a galaxy are related to its physical properties, as well as  its surrounding environment. Galaxy classification is fundamental in observational astronomy for understanding galaxy evolution and structure formation, since galaxies sometimes collide and merge. Traditionally performed by manual inspection of images, this method is impossible for large surveys like the Sloan Digital Sky Survey (SDSS) \citep{York2000SDSSI}, which catalogs nearly $10^9$ objects.

The exponential growth in data demands automated classification methods that scale efficiently. Machine learning and deep learning, especially convolutional neural networks (CNNs), have become key for automating morphology classification on large datasets. As a result, morphological galaxy classification using deep learning has become a hot topic in research, especially after the release of the Galaxy Zoo project (GZ1) \citep{Lintott2010}, which provides a curated dataset of reliable labels to train the models. Several studies have applied deep learning techniques to the GZ1 dataset. One of the most influential works is~\citep{Banerji2010}, where  tree-based classifiers were trained to discriminate among elliptical galaxies, spiral galaxies, and image artifacts, achieving classification accuracies exceeding 90\%.
\vspace{-6pt}

Building upon the success of GZ1, Galaxy Zoo 2 (GZ2) was developed to provide more detailed morphological classifications using a refined sample of galaxies from the previous release, as described in~\citep{Willett2013} for the survey and \citep{Hart2016} for the debiasing method. GZ2 focused on a subset of brighter and nearer galaxies from SDSS DR7 \citep{Abazajian2009}.

Using this dataset, we can find research with more detailed classifications like \citep{Vavilova2022}, which classified galaxies into five classes (we will use their classification thresholds as a baseline for our labeling system) using CNNs and GZ2 data. The authors reported an overall accuracy of 89.3\%. However, they noted lower performance in specific categories, such as cigar-shaped galaxies and edge-on galaxies, likely due to class imbalance or visual ambiguity. This class imbalance can lead the models to excessively focus on learning the features of the most represented classes while not learning enough of them for underrepresented classes. The model in~\citep{Zhu2019} was trained without addressing the problem of underrepresented classes, and although the final overall validation accuracy reached 95.2\%, the validation F1 score of cigar-shaped galaxies was only 64\%. Finally, the authors of~\citep{Ma2023} implemented a two-stage hierarchical approach, merging the two conflicting classes in the first model and separating them in the second using EfficientNet-B1 and one-hot encoding. Their method reached an accuracy of 96\% and incorporated several techniques to address data imbalance; however, the validation F1 score for cigar-shaped galaxies was still 76\% on their own data.

\begin{figure}[H]
    \includegraphics[width=\linewidth]{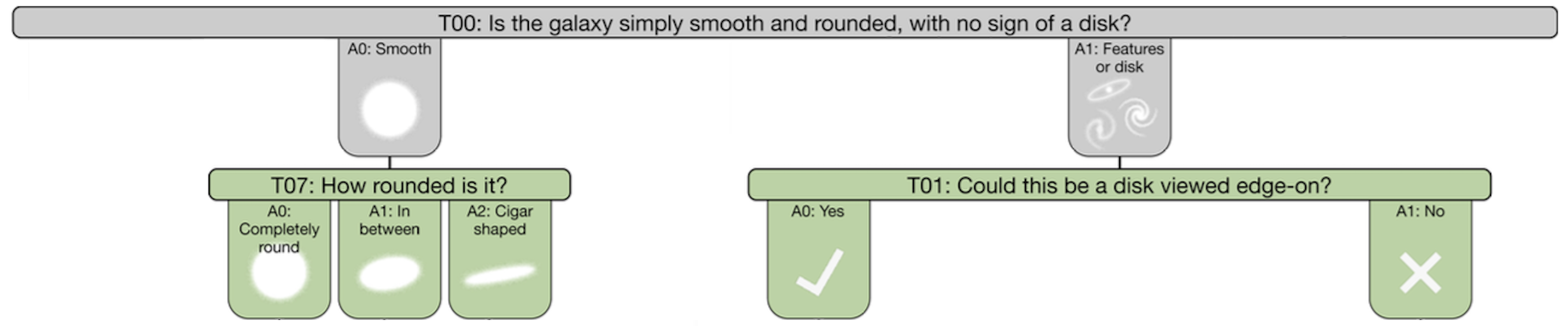}
    \caption{Part of the GZ2 decision tree representing the hierarchy of the morphological features.\label{fig:GZ2part}}
\end{figure}

In this paper, we propose an alternative hierarchical approach to address these problems inspired by the decision-making process used for object classification in the GZ2 project (see Figure~\ref{fig:GZ2part}). Our framework starts with a discriminator CNN that separates images into two broader classes of galaxies, which are later detailed by two specialized submodels. In this structure, some characteristics naturally exclude others (e.g., smooth galaxies cannot exhibit spiral arms), and thus the hierarchy separates visually similar but morphologically unrelated classes before any fine-grained discrimination takes place.

The main contribution of this work is the structure of the hierarchy. Unlike the hierarchical approach in \citep{Ma2023}, which merges the two conflicting classes (cigar-shaped and edge-on) at the first level and separates them afterward, our hierarchy follows the GZ2 decision tree and separates them at the first level into different morphological branches (smooth versus disk) so that the two most confused classes never compete within the same classifier. With small CNNs trained from scratch and without any class imbalance technique, this structure raises the end-to-end cigar-shaped F1 score to 0.93, compared with 0.87 for a flat five-class CNN with the same number of parameters and operations. Retrained on exactly our data, split, and test set, the method in~\citep{Ma2023} reaches similar performance (differences below one point in accuracy, macro F1, and cigar-shaped F1), but it relies on pretrained EfficientNet-B1 models, weighted sampling, and label smoothing, requires about 2.6 times more operations per image, and was trained on a GPU, whereas our CNNs can be trained on either a CPU or a GPU. In addition, we publicly release on Zenodo the classifications of the 15,173 test galaxies, including the class probabilities and the \mbox{prediction confidence.}

\section{Materials and Methods}

\subsection{Dataset}

\subsubsection{Galaxy Zoo}

Galaxy Zoo (GZ1) \citep{Lintott2010} is a citizen science survey in which volunteers classified galaxy images from the Sloan Digital Sky Survey (SDSS) \citep{York2000SDSSI} into three main categories: spiral, elliptical, or other. The final label for each galaxy was determined by the most frequent vote among participants. Following the success of GZ1, Galaxy~Zoo~2 (GZ2) \citep{Willett2013} was developed to obtain more detailed morphological classifications for a refined sample of nearer and brighter galaxies from SDSS DR7 \citep{Abazajian2009}, which is the dataset used in this project. This phase included 304,122 images of galaxies and used a hierarchical decision tree for visual classification, consisting of 11 questions (tasks) and 37 possible answers in total.

Volunteers contributed with over 16 million classifications using this decision tree, generating an extensive amount of data. This allowed the use of consistency of responses across different classification tasks, used to validate the dataset's reliability, following the GZ2 debiasing method described in \citep{Hart2016}.

\subsubsection{Dataset Retrieval}

The Galaxy Zoo 2 (GZ2) table dataset and documentation are publicly available from the official Galaxy Zoo website  (\url{https://gz2hart.s3.amazonaws.com/gz2_hart16.csv.gz} (accessed on 3 July 2026)) (GZ2, Table \ref{tab:5_feature_vectors}). The column description and format are also provided on the same website (\url{https://gz2hart.s3.amazonaws.com/gz2_hart16.txt} (accessed on 3 July 2026)). This table dataset contains all the votes and statistical information for all the answers, resulting in a 37-dimensional vector that represents each galaxy.

\begin{table}[H]
\caption{Morphological classes grouped by their parent branch in the GZ2 decision tree.\label{tab:5_feature_vectors}}
\begin{tabularx}{\textwidth}{CCC}
\toprule
\textbf{Parent} & \textbf{Morphology} & \textbf{GZ2 Answers} \\
\midrule
Smooth & Completely Rounded & T00 A0, T07 A0 \\
Smooth & In-Between & T00 A0, T07 A1 \\
Smooth & Cigar-Shaped & T00 A0, T07 A2 \\
Disk & Edge-On Disk & T00 A1, T01 A0 \\
Disk & Spiral Disk & T00 A1, T01 A1 \\
\bottomrule
\end{tabularx}
\end{table}

The associated galaxy images and mapping files are publicly accessible via Zenodo ({\url{https://zenodo.org/records/3565489} (accessed on 3 July 2026)}). There are 243,434 images  $424\times424$ in size in total. The project documentation indicates that the number of downloadable images is 0.08\% lower than the number of entries in the table data. These missing images are not systematically chosen, suggesting the dataset remains suitable for unbiased analysis, but it will require an extra preprocessing step to remove the rows corresponding to the missing images.

\subsubsection{Dataset Preparation}

The mapping file was merged with the Galaxy Zoo 2 dataset to enable a direct association between each image name and its corresponding objid. All entries without an available image were removed, resulting in a cleaned dataset containing 239,573 rows.

To label the images, we used the five commonly used morphological classes (rounded, in-between, cigar-shaped, edge-on, and spiral). Each class is defined by a parent branch of the GZ2 decision tree (smooth or disk) together with a more specific attribute that characterizes the morphology, following their natural constraints (see Table~\ref{tab:5_feature_vectors}).

To ensure that only reliable labels were used, we applied the thresholds of the GZ2 debiasing method described in~\citep{Hart2016}. According to this method, a label is considered reliable only if its vote fraction exceeds a specific threshold and the number of voters meets a minimum requirement. Following the methodology of previous studies, such as~\citep{Vavilova2022}, we adopted these thresholds, requiring more than 25 votes in every task involved in each class, to map our class definitions to the debiased data, as detailed in Table~\ref{tab:VavilovaThresh}. Applying these criteria excludes some data from the classification process, resulting in a total of 101,148 samples.

\begin{table}[H]
\caption{Classification criteria from~\citep{Vavilova2022}, based on GZ2 vote-fraction thresholds and the associated tasks for each morphological galaxy class. N\_Samples reflects the final class distribution.\label{tab:VavilovaThresh}}

\begin{tabularx}{\textwidth}{lcXc}
\toprule
\textbf{Class} & \textbf{Task} & \textbf{Selection Criteria} & \textbf{N\_Samples} \\
\midrule
0---Completely Rounded & T00 & $f\_smooth > 0.469$ & 31,294 \\
 & T07 & $f\_completely\_rounded > 0.5$ & \\
\midrule
1---Rounded In Between & T00 & $f\_smooth > 0.469$ & 36,586 \\
 & T07 & $f\_in\_between > 0.5$ & \\
\midrule
2---Cigar-Shaped & T00 & $f\_smooth > 0.469$ & 4909 \\
 & T07 & $f\_cigar\_shaped > 0.5$ & \\
\midrule
3---Edge-On Disk & T00 & $f\_disk\_or\_features > 0.43$ & 4342 \\
 & T01 & $f\_edge\_on > 0.602$ & \\
\midrule
4---Spiral Disk & T00 & $f\_disk\_or\_features > 0.43$ & 24,017 \\
 & T01 & $f\_not\_edgeon > 0.715$ & \\
 & T02 & $f\_spiral > 0.619$ & \\
\bottomrule
\end{tabularx}
\end{table}

\subsection{Hierarchical Labeling}

The GZ2 decision tree describes a galaxy from broad to specific features. Following this structure, and using the criteria described in Table~\ref{tab:VavilovaThresh}, each galaxy was assigned two labels: a coarse label identifying its parent branch (smooth or disk from task T00) and a fine label identifying its morphology within that branch (rounded, in-between, or cigar-shaped for smooth galaxies from task T07; edge-on or spiral for disk galaxies from tasks T01 \mbox{and T02}).

These labels imply a strict constraint: every smooth galaxy belongs to exactly one of the three smooth classes, and every disk galaxy belongs to exactly one of the two disk classes, as shown in Figure~\ref{fig:GZ2part}. The resulting five fine-grained classes match those described in the literature (see Table~\ref{tab:5_feature_vectors}).

\begin{figure}[H]
    \includegraphics[width=0.7\linewidth]{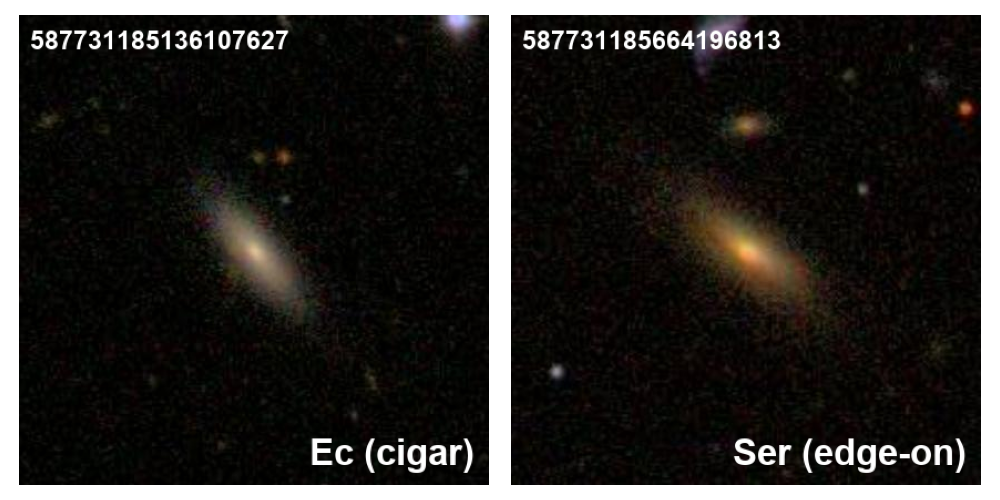}
    \caption{Cigar vs. edge-on morphology.\label{fig:cigarvsedgeon}}
\end{figure}

By analyzing the class distribution (see Table~\ref{tab:VavilovaThresh}), we can clearly observe that the cigar and edge-on classes are underrepresented. Moreover, these underrepresented classes show strong morphological similarities (see Figure~\ref{fig:cigarvsedgeon}), making it more challenging for the CNN to distinguish between them. This issue contributes to the misclassification of these specific classes, as discovered by previous studies described in Section~\ref{sec:intro}.

To address these challenges, we developed a hierarchical framework inspired by the GZ2 classification tree which mimics the human process of identifying morphological features from broad to specific characteristics. By adopting this structure, we mitigate the confusion between visually similar classes such as \textit{cigar-shaped} and \textit{edge-on} galaxies, since they are naturally separated into distinct morphological groups at the higher levels of \mbox{the hierarchy.}
\vspace{-6pt}

\subsection{Hierarchical CNNs}\label{sec:cnnarchitecture}

\subsubsection{CNN Architecture}

Our baseline architecture is inspired by the authors of~\citep{Vavilova2022}, who employed DenseNet-201 on $100\times100$ pixel images and obtained comparatively lower results on the cigar-shaped ($\sim$75\%) and completely rounded ($\sim$83\%) classes. We used a simple network trained from scratch on $128\times128$ images.

This baseline architecture consisted of an \textit{input layer} that defines the input image shape as (128, 128, 3) followed by three convolutional blocks, each consisting of a \textit{Conv2D} layer with ReLU activation and a \textit{MaxPooling2D} layer. The number of $3\times3$ filters increases from 32 to 64 and 128 across the blocks, allowing the network to learn progressively more complex spatial features such as edges, textures, and galaxy structures.

After feature extraction, a \textit{Flatten} layer converts the feature maps into a one-dimensional vector. This is followed by a \textit{Dense} layer with 128 neurons and ReLU activation to integrate the learned features. A \texttt{Dropout} layer with a rate of 0.5 is applied to reduce overfitting. Finally, the output layer is a \texttt{Dense} layer with $k$ output neurons and a softmax activation, producing a probability distribution over the target classes.

To separate the effect of the hierarchy from that of the model capacity, we also define a flat five-class baseline in which all classes are treated as independent outputs and the conditional structure of the GZ2 decision tree is ignored. Since the full hierarchy contains three CNNs, this baseline uses the same layers widened to match its total capacity: 46, 92, and 184 filters in the three convolutional blocks and 270 neurons in the dense layer, with $k=5$ output neurons. It has 9,930,909 parameters (9,914,823 for the three CNNs of the hierarchy) and about 291~M multiply--accumulate operations (MACs) per image (about 287~M for the hierarchy with hard routing; see Section~\ref{sec:training}). It is trained with the same data, split, augmentation, optimizer, and early-stopping criterion as the hierarchy.

\subsubsection{Hierarchical Structure}

\begin{figure}[H]
    \includegraphics[width=\linewidth]{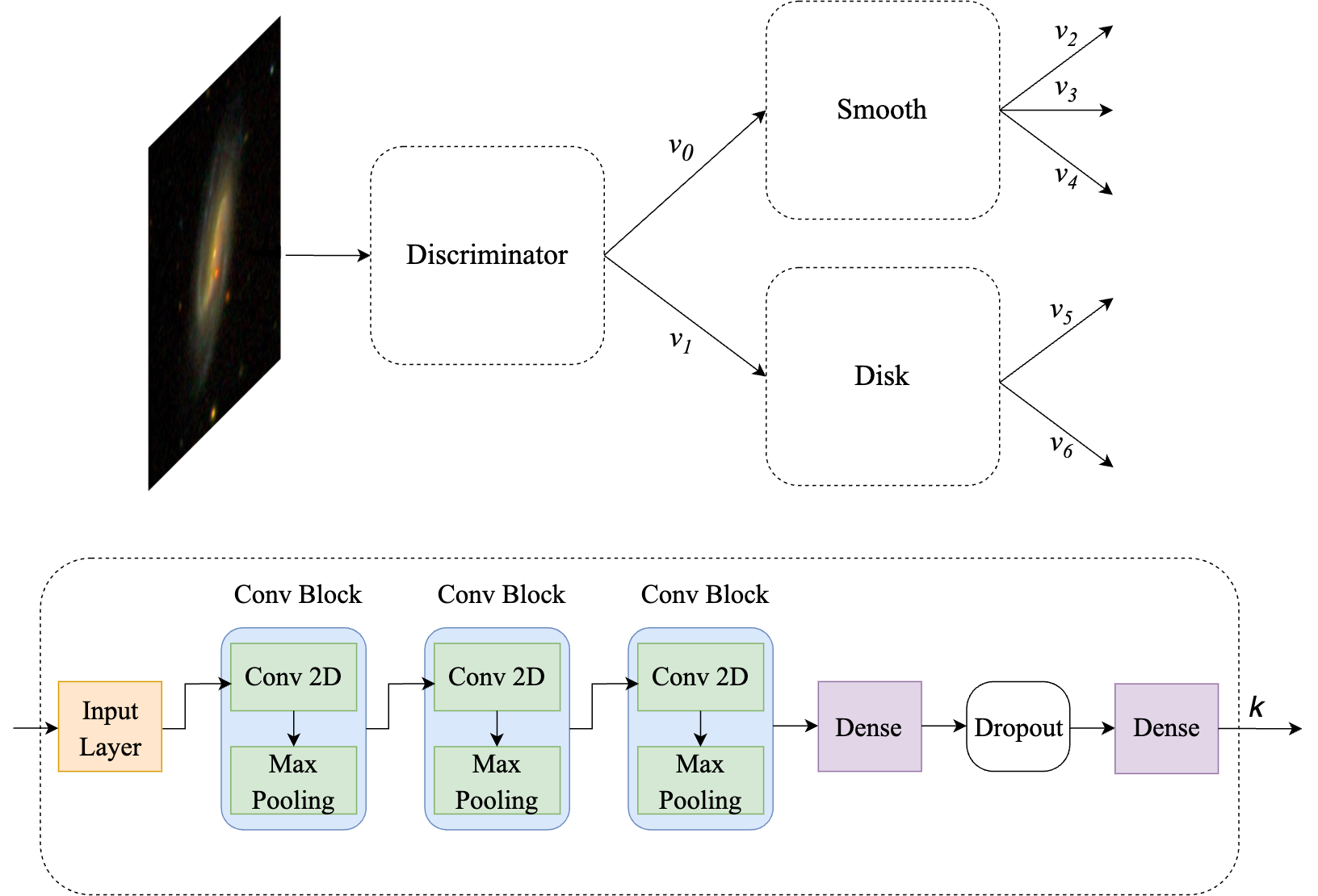}
    \caption{Diagram of the model. The upper panel shows the hierarchical structure of the model, while the lower panel illustrates the CNN architecture common to each model. Here, $k$ denotes the number of output neurons. For the Discriminator, $k = 2$; for Smooth, $k = 3$; and for Disk, $k = 2$.\label{fig:model}}
\end{figure}

Our hierarchical system consists of three CNNs, each based on the architecture described previously and illustrated in Figure~\ref{fig:model}. When trying to build our hierarchical system, we experimented first with a two-model hierarchical architecture similar to the approach proposed in~\citep{Ma2023} but using our baseline model, obtaining a similar result and the same problems. Through iterative testing and evaluation, we ultimately developed a three-model hierarchical architecture, which is summarized in Table~\ref{tab:hierarchy_levels}.
 
\vspace{-9pt}

\begin{table}[H]
\caption{Classification task, training data, and number of output classes $k$ at each level of the hierarchy. Levels 2a and 2b are mutually exclusive branches selected by the Level~1 prediction.\label{tab:hierarchy_levels}}
\begin{tabularx}{\textwidth}{l>{\hsize=1.2\hsize\centering\arraybackslash}X>{\hsize=0.8\hsize\centering\arraybackslash}Xc}
\toprule
\textbf{Level} & \textbf{Task} & \textbf{Training Data} & \boldmath\textbf{$k$} \\
\midrule
1---Discriminator & smooth vs.\ disk & all galaxies & 2 \\
2a---Smooth submodel & rounded, in-between, or cigar & smooth galaxies only & 3 \\
2b---Disk submodel & edge-on or spiral & disk galaxies only & 2 \\
\bottomrule
\end{tabularx}
\end{table}

The discriminator is the first (and only mandatory) stage; it is trained on the full dataset to distinguish smooth from disk galaxies. Because these two classes pool all smooth and all disk galaxies, the discriminator sees far more examples of each than any single fine-grained class would provide, which is what mitigates the underrepresented class problem at this level.

The discriminator's predicted label determines which of the two submodels processes the image at inference time; if the galaxy is predicted as smooth, then the image is routed to the smooth submodel, which predicts rounded, in-between, or cigar-shaped, and if it is predicted as disk, then it is routed to the disk submodel, which predicts edge-on or spiral. Each submodel is trained only on the subset of galaxies belonging to its own branch, and thus the three models never share output classes, and the smooth and disk separation performed at Level~1 is preserved throughout the hierarchy. This is also why the cigar-shaped and edge-on classes, visually similar but morphologically unrelated (Figure~\ref{fig:cigarvsedgeon}), never compete against each other directly; they are pulled apart at Level~1, before either submodel has to discriminate between fine-grained classes.

As a consequence, the final prediction for an image is the pair formed by one Level~1 label and one Level~2 label (e.g., smooth and cigar-shaped for a cigar-shaped galaxy), and an error at Level~1 propagates directly to Level~2, since it determines which submodel---and therefore which set of classes---the image is evaluated against.

The final hierarchical structure is shown in Figure~\ref{fig:model}.

\subsubsection{Data Augmentation}

To improve the generalization ability of the CNN and prevent overfitting, a data augmentation strategy was implemented. The data augmentation operations are applied conditionally when the parameter \texttt{augment=True} to apply augmentation only during training. For each image in a batch, the following random transformations are performed:
\begin{enumerate}
    \item {Horizontal flip:}
 With a probability of 0.5, the image is flipped horizontally. This operation helps the model learn invariance to left--right orientations, which are often irrelevant in galaxy morphology classification;

    \item {Random rotation:} The image is rotated by an angle $\theta \in [-15^\circ, 15^\circ]$. The rotation is performed using OpenCV's affine transformation matrix. This simulates different galaxy orientations and increases the rotational robustness of the model;

    \item {Random zoom:} A random zoom factor $z \in [0.9, 1.1]$ with padding or crop is applied to simulate variations in apparent galaxy size and distance.
\end{enumerate}

After augmentation, all images are normalized by dividing pixel values by 255.0, ensuring they lie in the range $[0, 1]$.

The data augmentation strategy is key, as it introduces controlled randomness in galaxy orientation, scale, and reflection. This process artificially enlarges the training dataset and enhances the model's robustness. Without this approach, the overall accuracy decreases by up to 2\%.

\subsubsection{Training}\label{sec:training}

The dataset is split into training, validation, and test sets using a 70:15:15 ratio, resulting in 70,803, 15,172, and 15,173 samples, respectively. The split is performed once after filtering, ensuring that no galaxy appears in more than one partition. The submodel training sets are strict subsets of the global training split. This design prevents any form of data leakage between stages of the hierarchy.

Each model is trained separately; the three CNNs differ only in their training subset (all galaxies for the discriminator, only smooth galaxies for the \textit{smooth} submodel, and only disk galaxies for the \textit{disk} submodel; see Table~\ref{tab:hierarchy_levels}) and in the number of output classes.

Each model is trained using the Adam optimizer with a default learning rate of $10^{-3}$ and the categorical cross-entropy loss function (Equation~\eqref{eq:xentropy}), being suitable for multi-class classification tasks:
\begin{equation}
    L = -\frac{1}{N} \sum_{n=1}^{N} \sum_{i=1}^{C} y_{n,i} \log(\hat{y}_{n,i}),
\label{eq:xentropy}
\end{equation}
where $C$ is the number of classes, $N$ is the number of samples, $y_{n,i}$ is the true label, and $\hat{y}_{n,i}$ is the predicted probability.

In the output layer, class probabilities are computed using a softmax activation (Equation~\eqref{eq:softmax}):
\begin{equation}
\hat{y}_i = \mathrm{softmax}(z_i) = \frac{e^{z_i}}{\sum_{j=1}^{C} e^{z_j}},
\label{eq:softmax}
\end{equation}
where $z_i$ is the logit for class $i$, $\hat{y}_i$ is the predicted probability of class $i$, and $C$ is the total number of classes.

Training runs have a maximum of 25 epochs with a batch size of 32. Early stopping monitors validation accuracy with a patience of five epochs, restoring the best-performing weights. The split is generated with the scikit-learn \texttt{train\_test\_split} function (\texttt{random\_state} = 42). For the multi-seed experiments (Section~\ref{sec:results}), the random seeds of Python 3.12.3, NumPy 2.0.2, and TensorFlow 2.18.0 are fixed, and deterministic operations are enabled. All the models of our approach (the hierarchy and the flat baseline) were trained on a CPU (AMD EPYC 9354, 32 vCPUs), and the same code can also be trained on a GPU.

Each CNN of our hierarchy has about 3.3~M parameters, with most of them (3.2~M) being in the first dense layer, and thus the full hierarchy has about 9.9~M parameters. Each CNN requires about 143~M multiply--accumulate operations (MACs) per $128\times128$ image. Therefore, the hierarchy requires about 287~M MACs per image with hard routing. On a CPU (AMD EPYC 9354, 32 vCPUs), the discriminator takes about 40 min to train, and the smooth and disk submodels take about 35 and 20 min, respectively, as they use fewer images; the inference time on the same CPU is about 1.7~ms per image (0.85~ms for each CNN).

\begin{figure}[H]
\subfloat[\centering]{\includegraphics[width=0.48\linewidth]{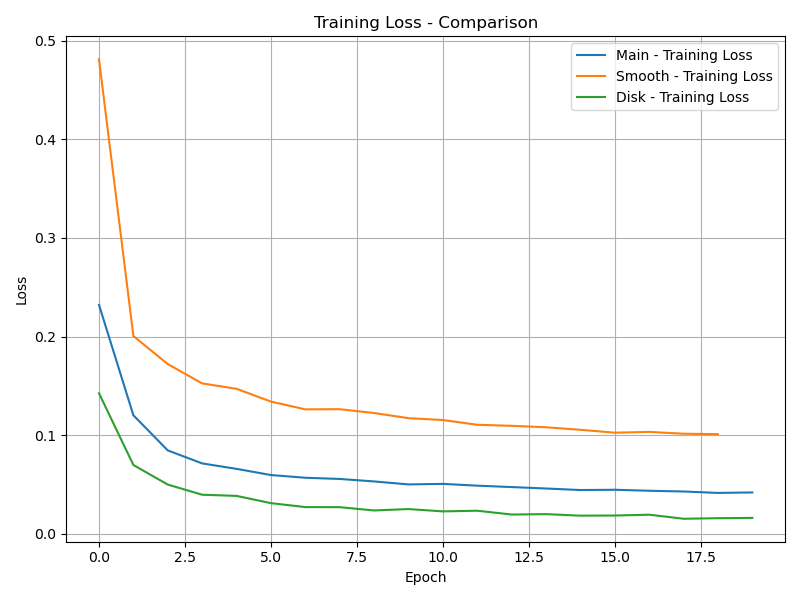}\label{fig:allloss}}
\hfill
\subfloat[\centering]{\includegraphics[width=0.48\linewidth]{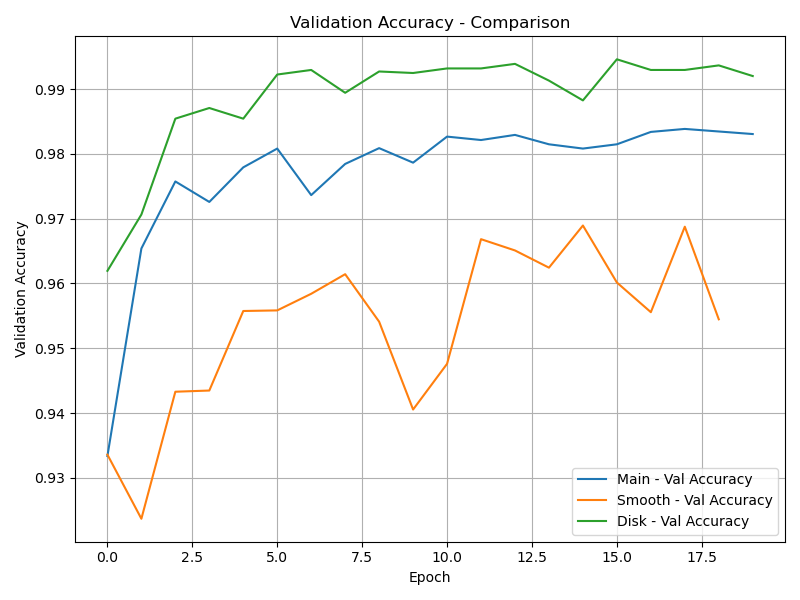}\label{fig:allacc}}
\caption{Curves for training loss and validation accuracy for each model in the hierarchy. The horizontal axis represents the number of epochs (max 25) for every model. Main = Discriminator. (\textbf{a})~Training loss over epochs for each model in the hierarchy. (\textbf{b}) Validation accuracy over epochs for each model in the hierarchy.\label{fig:trainresults}}
\end{figure}

During training, accuracy and loss are tracked for both training and validation sets. Figure~\ref{fig:trainresults}a shows the training loss comparison across the three models, and Figure~\ref{fig:trainresults}b shows the validation accuracy over epochs. The final weights correspond to the best validation accuracy reached, which is at epoch~17 for the discriminator, epoch~15 for the disk submodel, and epoch~17 for the smooth submodel.

\vspace{-12pt}

\subsection{Evaluation Metrics}\label{sec:metrics}

Each model in the hierarchy is evaluated using standard classification metrics, namely accuracy, precision, recall, and F1 score, together with their macro- and weighted-averaged forms to account for class imbalance. Macro averaging weights every class equally, while weighted averaging scales each class's contribution by its support; reporting both therefore reveals whether performance gains are driven by the majority classes or hold consistently across the underrepresented ones. These metrics are computed independently for the discriminator and for each submodel, providing a complete evaluation at every level of \mbox{the hierarchy.}

We additionally evaluate a confidence-based rejection scheme on the full hierarchy. For each image $x$, the discriminator provides the probability $p_D(b \mid x)$ of each parent branch, and the submodel of branch $b$ provides the probability $p_b(j \mid x)$ of each fine-grained class $j$ within that branch. The joint probability of each of the five classes is
\begin{equation}
    P(b, j \mid x) = p_D(b \mid x)\, p_b(j \mid x).
\label{eq:jointprob}
\end{equation}

The predicted class is the one with the highest joint probability (argmax), and the confidence is that maximum value. For example, if the discriminator gives smooth $= 0.9$, and the smooth submodel gives cigar-shaped $= 0.8$, then the confidence of the cigar-shaped prediction is $0.9 \times 0.8 = 0.72$. We evaluate both submodels for every image. Since the discriminator is binary, a prediction can only reach a confidence greater than or equal to any $\tau > 0.5$ on the branch preferred by the discriminator. Thus, for retained images, this is equivalent to hard routing. A prediction is accepted only if its confidence is greater than or equal to a threshold $\tau$ and is otherwise discarded. We report the accuracy and the cigar-shaped F1 score on the retained subset, together with the number of retained and discarded images, for $\tau \in \{0.6, 0.7, 0.8\}$.

To compare our hierarchy with HIWL (Section~\ref{sec:discussion}) and with the flat CNN of the same capacity, all evaluated on the same test galaxies, we used a paired bootstrap. In each of 1000 resamples of the test set, the accuracy, macro F1, and cigar-shaped F1 scores of the models were computed on the same resampled galaxies and averaged over the five seeds of each model, and the 95\% confidence interval of their difference (ours minus the compared model) was obtained from the 2.5th and 97.5th percentiles.

\section{Results}\label{sec:results}

We validated the final architecture by running inference on the test set with the pretrained models, routing each image through the discriminator to the corresponding submodel (Section~\ref{sec:cnnarchitecture}). Since Level~1 errors propagate to the final prediction, the accuracy of the discriminator is critical for the overall performance of the system.

The final results are presented in the classification reports based on the previously defined metrics. The classification report for the discriminator is shown in Table~\ref{tab:discriminator_report}, while the reports for the \textit{smooth} and \textit{disk} submodels are provided in Tables~\ref{tab:smooth_report} and~\ref{tab:disk_report}, respectively.

\begin{table}[H]
\caption{Classification report for testing data: discriminator (Smooth or Disk).\label{tab:discriminator_report}}
\begin{tabularx}{\textwidth}{lCCCC}
\toprule
\textbf{Class} & \textbf{Precision} & \textbf{Recall} & \textbf{F1} & \textbf{Support} \\
\midrule
Smooth & 0.99 & 0.99 & 0.99 & 10,908 \\
Disk & 0.98 & 0.98 & 0.98 & 4265 \\
\midrule
\textbf{Acc.} &  &  & 0.99
 & 15,173 \\
\textbf{M. Avg} & 0.99 & 0.98 & 0.98 & 15,173 \\
\textbf{W. Avg} & 0.99 & 0.99 & 0.99 & 15,173 \\
\bottomrule
\end{tabularx}
\end{table}

\begin{table}[H]
\caption{Classification report for testing data: smooth submodel (Round, In-Between, or Cigar).\label{tab:smooth_report}}
\begin{tabularx}{\textwidth}{lCCCC}
\toprule
\textbf{Class} & \textbf{Precision} & \textbf{Recall} & \textbf{F1} & \textbf{Support} \\
\midrule
Round & 0.95 & 0.98 & 0.96 & 4719 \\
In-Between & 0.98 & 0.97 & 0.97 & 5468 \\
Cigar & 0.99 & 0.90 & 0.94 & 721 \\
\midrule
\textbf{Acc.} &  &  & 0.97
 & 10,908 \\
\textbf{M. Avg} & 0.97 & 0.95 & 0.96 & 10,908 \\
\textbf{W. Avg} & 0.97 & 0.97 & 0.97 & 10,908 \\
\bottomrule
\end{tabularx}
\end{table}

From these tables, we can observe strong overall results, with precision, recall, and F1 scores all being at least 89\% across all galaxy features. After performing inference with all the images from the test set, we observe that the model performed well on the held-out \mbox{test set.}

Tables~\ref{tab:discriminator_report}--\ref{tab:disk_report} evaluate each model independently, with the submodels evaluated on the galaxies of their true branch and therefore assuming correct routing. Tables~\ref{tab:confusion} and~\ref{tab:e2e_report} instead report the confusion matrix and the classification report of the complete end-to-end pipeline on the full test set (15,173 images, no confidence threshold) using real (hard) routing, in which each image was processed only by the submodel selected by the discriminator. The end-to-end overall accuracy was 96.7\%. The largest confusion was between rounded and in-between galaxies (273 images in total). Cigar-shaped and edge-on galaxies, which belong to different branches, were confused in 67 cases (31 cigar-shaped galaxies predicted as edge-on and 36 edge-on galaxies predicted as cigar-shaped), which could only originate at the discriminator.

\begin{table}[H]
\caption{Classification report for testing data: disk submodel (Edge-on or Spiral).\label{tab:disk_report}}
\begin{tabularx}{\textwidth}{lCCCC}
\toprule
\textbf{Class} & \textbf{Precision} & \textbf{Recall} & \textbf{F1} & \textbf{Support} \\
\midrule
Edge-On & 0.89 & 0.99 & 0.94 & 635 \\
Spiral & 1.00 & 0.98 & 0.99 & 3630 \\
\midrule
\textbf{Acc.} &  &  & 0.98
 & 4265 \\
\textbf{M. Avg} & 0.95 & 0.98 & 0.96 & 4265 \\
\textbf{W. Avg} & 0.98 & 0.98 & 0.98 & 4265 \\
\bottomrule
\end{tabularx}
\end{table}

\begin{table}[H]
\caption{Confusion matrix of the end-to-end hierarchical pipeline on the test set (15,173 images, hard routing, no confidence threshold). Rows are true classes, and columns are predicted classes.\label{tab:confusion}}
\begin{tabularx}{\textwidth}{lCcCCC}
\toprule
\textbf{True or Predicted} & \textbf{Rounded} & \textbf{In-Between} & \textbf{Cigar} & \textbf{Edge-On} & \textbf{Spiral} \\
\midrule
Rounded & 4595 & 102 & 0 & 0 & 22 \\
In-Between & 171 & 5266 & 5 & 0 & 26 \\
Cigar & 0 & 17 & 667 & 31 & 6 \\
Edge-On & 1 & 9 & 36 & 582 & 7 \\
Spiral & 14 & 43 & 1 & 16 & 3556 \\
\bottomrule
\end{tabularx}
\end{table}

\begin{table}[H]
\caption{Classification report for testing data: end-to-end hierarchical pipeline (five classes, hard routing, no confidence threshold).\label{tab:e2e_report}}
\begin{tabularx}{\textwidth}{lCCCC}
\toprule
\textbf{Class} & \textbf{Precision} & \textbf{Recall} & \textbf{F1} & \textbf{Support} \\
\midrule
Rounded & 0.96 & 0.97 & 0.97 & 4719 \\
In-Between & 0.97 & 0.96 & 0.97 & 5468 \\
Cigar & 0.94 & 0.93 & 0.93 & 721 \\
Edge-On & 0.93 & 0.92 & 0.92 & 635 \\
Spiral & 0.98 & 0.98 & 0.98 & 3630 \\
\midrule
\textbf{Acc.} &  &  & 0.97
 & 15173 \\
\textbf{M. Avg} & 0.96 & 0.95 & 0.95 & 15173 \\
\textbf{W. Avg} & 0.97 & 0.97 & 0.97 & 15173 \\
\bottomrule
\end{tabularx}
\end{table}

To isolate the effect of the hierarchy from that of the model capacity, we trained a flat five-class classifier with the same capacity as the full hierarchy (Section~\ref{sec:cnnarchitecture}), with the same data, split, augmentation, and training procedure so that the only difference was the class structure. Table~\ref{tab:ablation} compares both models over five random seeds. The hierarchy was better in terms of  accuracy, macro F1 score, and cigar-shaped F1 score, and the 95\% confidence intervals of the paired-bootstrap differences excluded zero in the three metrics. Therefore, the improvement is not explained by the number of parameters.

The variability in the results was tested over five random seeds on the same split. Table~\ref{tab:hiwl} compares our hierarchy with HIWL \citep{Ma2023} retrained on the same data and split (see Section~\ref{sec:discussion}) and with the flat CNN of the same capacity. HIWL was slightly better in terms of overall accuracy and macro F1 score, whereas our hierarchy was slightly better for the cigar-shaped F1 score. The paired bootstrap of the difference (ours minus HIWL) gave $-0.73$ points in accuracy (95\% CI $[-0.95, -0.51]$), $-0.0054$ in macro F1 score ($[-0.0078, -0.0030]$), and $+0.0078$ in cigar-shaped F1 score ($[+0.0025, +0.0131]$). Both models performed within one point of each other, while the flat CNN was clearly worse in the three metrics.

Applying the confidence-based rejection scheme described in Section~\ref{sec:metrics} (Equation~\eqref{eq:jointprob}) increased the accuracy at the cost of discarding low-confidence predictions, as summarized in Table~\ref{tab:confidence}. With a threshold of $\tau = 0.70$, 14,552 of the 15,173 test images (95.9\%) were retained,  621 (4.1\%) were discarded, and the accuracy on the retained subset rose from 97\% to 98.1\%, with a cigar-shaped F1 score of 0.9605. The inference results are publicly available at \url{https://zenodo.org/records/23693139}.

\begin{figure}[H]
\centering
\subfloat[\centering]{\includegraphics[width=\linewidth]{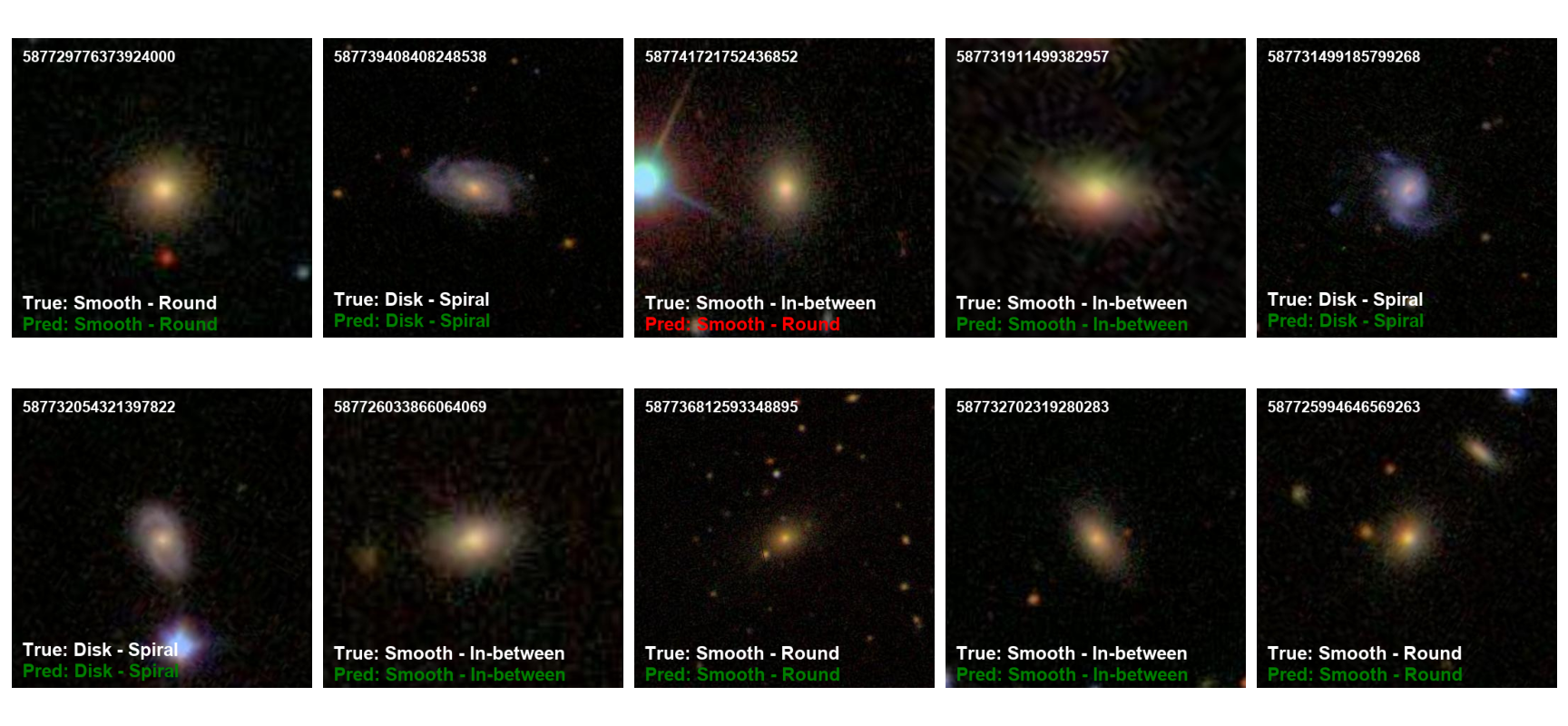}\label{fig:overallres}}\\
\subfloat[\centering]{\includegraphics[width=\linewidth]{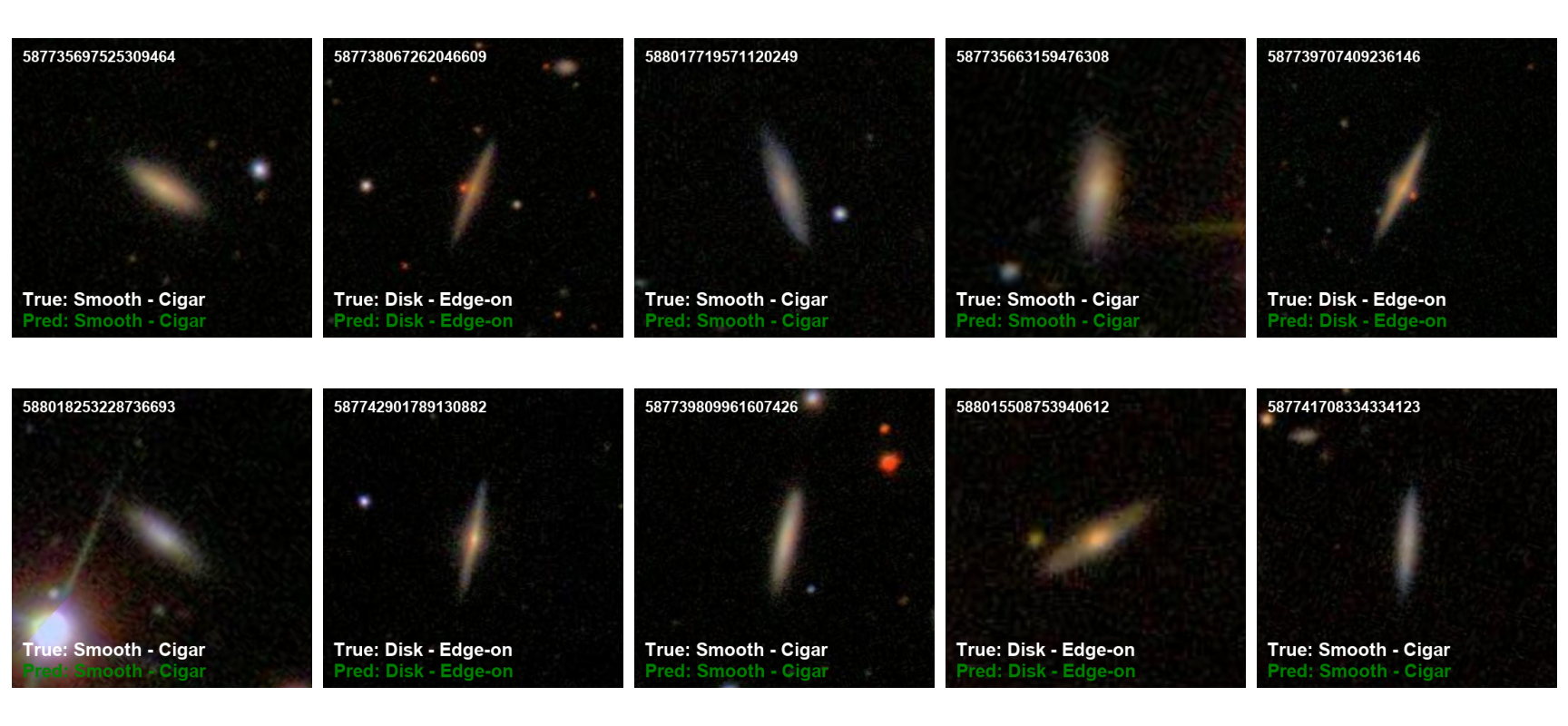}\label{fig:cigaredgeonres}}
\caption{Examples of classification results and corresponding galaxy images. (\textbf{a}) First examples from the test set, showing true and predicted features. (\textbf{b}) Random \textit{Cigar} and \textit{Edge-On} galaxies from the test set, showing true and predicted features (green: true = predicted; red: true $\not=$ predicted).\label{fig:resimages}}
\end{figure}

We show examples of test images along with their labels in Figure~\ref{fig:resimages}a,b.

\vspace{-6pt}

\begin{table}[H]
\caption{Ablation: flat five-class classifier with the capacity of the full hierarchy (9.93~M parameters) vs. hierarchical pipeline (9.91~M parameters), using the same data, split, and training procedure (test set, 15,173 images, no confidence threshold). Mean $\pm$ sample standard deviation over five seeds; $\Delta$~=~hierarchy $-$ flat, with the 95\% paired-bootstrap confidence interval.\label{tab:ablation}}
\begin{tabularx}{\textwidth}{l>{\hsize=0.8\hsize\centering\arraybackslash}X>{\hsize=0.8\hsize\centering\arraybackslash}X>{\hsize=1.4\hsize\centering\arraybackslash}X}
\toprule
\textbf{Metric} & \textbf{Flat} & \textbf{Hierarchical} & \boldmath\textbf{$\Delta$ (95\% CI)} \\
\midrule
Accuracy (\%) & $94.03 \pm 0.50$ & $96.37 \pm 0.25$ & \mbox{$+2.34$ $[+1.93, +2.75]$} \\
Macro F1 & $0.9020 \pm 0.0067$ & $0.9495 \pm 0.0025$ & \mbox{$+0.0475$ $[+0.0398, +0.0552]$} \\
Cigar F1 & $0.8655 \pm 0.0177$ & $0.9251 \pm 0.0061$ & \mbox{$+0.0596$ $[+0.0465, +0.0727]$} \\
\bottomrule
\end{tabularx}
\end{table}

\vspace{-6pt}

\begin{table}[H]
\caption{Comparison of our hierarchy with HIWL \citep{Ma2023} retrained on our data and split and with the flat CNN of the same capacity as the hierarchy (test set, 15,173 images). Mean $\pm$ sample standard deviation over five seeds for the three models.\label{tab:hiwl}}
\begin{tabularx}{\textwidth}{lCCC}
\toprule
\textbf{Model} & \textbf{Accuracy (\%)} & \textbf{Macro F1} & \textbf{Cigar F1} \\
\midrule
Hierarchy (ours) & $96.37 \pm 0.25$ & $0.9495 \pm 0.0025$ & $0.9251 \pm 0.0061$ \\
HIWL (retrained) & $97.10 \pm 0.10$ & $0.9549 \pm 0.0015$ & $0.9173 \pm 0.0027$ \\
Flat & $94.03 \pm 0.50$ & $0.9020 \pm 0.0067$ & $0.8655 \pm 0.0177$ \\
\bottomrule
\end{tabularx}
\end{table}

\begin{table}[H]
\caption{Accuracy and cigar-shaped F1 score on the retained subset of the test set (15,173 images) as a function of the confidence threshold $\tau$. Percentages are relative to the full test set.\label{tab:confidence}}
\begin{tabularx}{\textwidth}{CCCCCc}
\toprule
\boldmath\textbf{$\tau$} & \textbf{Retained} & \textbf{Removed} & \textbf{Accuracy} & \textbf{Cigar F1} & \textbf{Cigar Support} \\
\midrule
0.6 & 14,891 & 282 (1.9\%) & 0.9741 & 0.9503 & 679 \\
0.7 & 14,552 & 621 (4.1\%) & 0.9810 & 0.9605 & 636 \\
0.8 & 14,132 & 1041 (6.9\%) & 0.9869 & 0.9741 & 580 \\
\bottomrule
\end{tabularx}
\end{table}

\section{Discussion}\label{sec:discussion}

We compared the end-to-end hierarchical pipeline (Table~\ref{tab:e2e_report}) with HIWL~\citep{Ma2023}, the closest hierarchical approach, retrained with the code released by the authors ({\url{https://github.com/xrli/hiwl}} (accessed on 28 November 2026)) while using its original settings (EfficientNet-B1 models initialized with ImageNet weights) and our data, labels, filtering, and split, with the test set used only for the final evaluation so that the comparison was controlled. The per-class F1 scores (the most representative metric in this case) are shown in Table~\ref{tab:validation_results}. Both models obtained similar values in every class (differences of at most 0.01), and the overall results over five seeds were within one point (Table~\ref{tab:hiwl}).

Other studies on the same five-class task reported overall accuracies of 89.3\% \citep{Vavilova2022}, 95.2\%~\citep{Zhu2019}, 95\% \citep{Gupta2022}, and 96.32\% \citep{Ma2023}, with F1 scores for the cigar-shaped class between 0.54 and 0.76. These values are mentioned only as a baseline reference, since each study used its own data selection, splits, and filtering, and they could not be compared directly with ours.

Since we did not find recent studies that specifically classified the more general categories (\textit{smooth} or \textit{disk}), we only evaluated the five-class end-to-end performance. Nevertheless, the discriminator can be considered highly reliable, given its overall accuracy of~99\%.

\begin{table}[H]
\caption{Per-class F1 scores of HIWL \citep{Ma2023} retrained on our data and split (one run, seed 0) and of our hierarchical pipeline (model of Tables~\ref{tab:confusion} and~\ref{tab:e2e_report}), evaluated on the same test set.\label{tab:validation_results}}
\begin{tabularx}{\textwidth}{lCC}
\toprule
\textbf{Class} & \textbf{HIWL (Retrained)} & \textbf{Ours} \\
\midrule
C. Rounded  & 0.97 & 0.97 \\
In-Between  & 0.97 & 0.97 \\
Cigar       & 0.92 & 0.93 \\
Edge-On     & 0.92 & 0.92 \\
Spiral      & 0.99 & 0.98 \\
\bottomrule
\end{tabularx}
\end{table}

Table~\ref{tab:cost} compares the computational cost of our hierarchy (Section~\ref{sec:training}) with that of HIWL retrained on our data and with the flat CNN of the same capacity. Our hierarchy has fewer parameters than HIWL (9.9~M vs.\ 13.0M) and requires about 2.6 times fewer MACs per image with hard routing (287~M vs.\ 747~M, where the second-level model of HIWL only processes the 8.9\% of the test images assigned to the merged class). Training one seed of HIWL took about 3~h on an NVIDIA A100 GPU (about 75 and 105 epochs for its two models), whereas the three CNNs of our hierarchy were trained in about 95~min on a CPU; on the same CPU, the inference time per image (32 threads, batch size of one) was about 1.7~ms for our hierarchy and about 74~ms for HIWL. Moreover, our CNNs were trained from scratch without pretrained weights, weighted sampling, or label smoothing, and they can be trained on either a CPU or a GPU, whereas HIWL, which is based on two EfficientNet-B1 models, was trained on a GPU due to code restrictions. The flat CNN of the same capacity had a similar number of parameters and operations as the hierarchy but with lower performance (Table~\ref{tab:ablation}).

\begin{table}[H]
\caption{Computational cost of our hierarchy, HIWL \citep{Ma2023} retrained on our data, and the flat CNN of the same capacity as the hierarchy. MACs are per $128\times128$ image (ours) or $240\times240$ image (HIWL) with hard routing. Training times are per seed. Inference times were measured on the same CPU (AMD EPYC 9354, 32 threads).\label{tab:cost}}
\small
\begin{tabularx}{\textwidth}{lCCCCC}
\toprule
\textbf{Model} & \textbf{Param.} & \textbf{MACs} & \textbf{Training Time} & \textbf{Training Hardware} & \textbf{CPU Inference} \\
\midrule
Hierarchy (ours) & 9.91~M & 287~M & $\sim$95~min & CPU & 1.7~ms \\
HIWL (retrained) & 13.03~M & 747~M & $\sim$3~h & GPU (A100) & 74.1~ms \\
Flat, same capacity & 9.93~M & $\sim$291~M & $\sim$2.2~h & CPU & -- \\
\bottomrule
\end{tabularx}
\end{table}

The accuracies with the rejection scheme (Table~\ref{tab:confidence}) were computed only on the retained images and thus  are not comparable with the overall accuracies in Tables~\ref{tab:e2e_report} and~\ref{tab:hiwl}. The discarded images (4.1\% of the test set at $\tau = 0.70$) could be reviewed manually, as in Galaxy Zoo. The joint confidence is a relative ranking of the predictions and not a calibrated probability, since softmax outputs are not necessarily calibrated.

Regarding the misclassified images, errors at the discriminator (about 1\% of the test set) were inherently propagated through the hierarchy, since the image was then evaluated against the wrong set of classes. Within the \textit{smooth} submodel, the errors mostly occurred in galaxies lying near the threshold between classes or in adjacent classes, where the distinction was intrinsically ambiguous. For instance, the cigar-shaped galaxies misclassified by the \textit{smooth} submodel were all assigned to the adjacent in-between class, whereas in the end-to-end pipeline (Table~\ref{tab:confusion}), most of the 54 misclassified cigar-shaped galaxies were predicted to be edge-on (31), with the rest mainly predicted as in-between (17), reflecting the visual similarity between cigar-shaped and edge-on galaxies at the discriminator level. In addition, Galaxy Zoo labels come from both expert and non-expert volunteers, who may not systematically use cues such as color to decide the galaxy type, although such cues could help in some cases, such as to separate cigar-shaped from edge-on galaxies in the discriminator.

\section{Conclusions}

This work aimed to address common challenges identified during the analysis of the state of the art in deep learning methods for automated galaxy classification. The identified problems, which are similarities between classes and class imbalance, have been the focus of attempts in previous studies and form the primary objectives of our work.

By deeply analyzing the GZ2 dataset, we identified an implicit structure to handle imbalanced and similar morphological classes. The solution became evident when observing how humans classify the images, leading us to design a hierarchical CNN framework that leverages the natural relationships within the data. While previous research has gradually improved results, the \textit{Cigar} class remained consistently problematic (see Section~\ref{sec:intro}); our approach reached an F1 score of $0.925 \pm 0.006$ for this class, compared with $0.87 \pm 0.02$ for a flat CNN with the same number of parameters and operations, and a similar value ($0.917 \pm 0.003$) for the pretrained hierarchical method HIWL retrained on the same data. These results show that in this case, exploiting the hierarchical structure of the data improved the performance of a flat model of the same capacity, and this was competitive with a larger pretrained hierarchical method while using simpler models.

Our model reached an accuracy of 96.7\% and an F1 score of 0.93 for the cigar class, with $96.37 \pm 0.25$\% and $0.925 \pm 0.006$ over five random seeds. It is a model trained from scratch, and it uses no additional technique to address class imbalances. Its performance was within one point of HIWL retrained on our data in terms of accuracy, macro F1 score, and cigar-shaped F1 score, with 2.6 times fewer operations per image, a shorter training time (about 95~min on a CPU versus about 3~h on a GPU), and the possibility of being trained on either a CPU or a GPU. Furthermore, discarding the predictions with a joint confidence below 0.70 (4.1\% of the test set) raised the accuracy to 98.1\% and the cigar-shaped F1 score to 0.96.

This study has limitations that restrict the generality of its conclusions. All the experiments used a single dataset (GZ2 images from SDSS, with GZ2 vote-based labels) and a single train/validation/test split, and thus the seeds only accounted for the variability in the training and  confidence intervals only for the sampling of the test set. The performance on other surveys, image qualities, label definitions, or other hierarchical classification problems was not tested, and the results should not be extrapolated beyond this setting.

In future work, we plan to apply the same strategy to newer datasets, such as DESI images with the latest Galaxy Zoo votes, and to extend it to deeper levels of the GZ2 decision tree, where finer morphological features will be required.

\vspace{6pt}

\authorcontributions{Conceptualization, C.V., C.D., M.G.P., and M.M.; methodology, C.V. and M.G.P.; software, C.V.; validation, C.V.; formal analysis, C.V.; investigation, C.V.; resources, C.V.; data curation, C.V.; writing---original draft preparation, C.V.; writing---review and editing, C.V., C.D., M.G.P., and M.M.; visualization, C.V.; supervision, C.D., M.G.P., and M.M.; project administration, C.D., M.G.P., and M.M.; funding acquisition, C.D., M.G.P., and M.M. All authors have read and agreed to the published version of the manuscript.}

\funding{This research was funded by the EU HORIZON-CL4-2023-SPACE-01-71 SPACIOUS project, Ref. 101135205; the Spanish Ministry of Science MCIN/AEI/10.13039/501100011033 and the EU FEDER through the coordinated grant PID2024-157964OB-C22; and the Xunta de Galicia and the European Union, grants ED431B 2024/21 and CITIC ED431G 2023/01.}

\institutionalreview{Not applicable.}

\informedconsent{Not applicable.}

\dataavailability{The Galaxy Zoo 2 tables and images used in this study are publicly available at \url{https://gz2hart.s3.amazonaws.com/gz2_hart16.csv.gz} (accessed on 3 July 2026) and \url{https://zenodo.org/records/3565489} (accessed on 3 July 2026), respectively. The classifications of the held-out test set produced by the hierarchical model (15,173 galaxies, including class probabilities and prediction confidence) are available at Zenodo \url{https://zenodo.org/records/23693139}. The code developed for this work, including the scripts used to retrain HIWL and to train the flat baseline, is available upon request from the corresponding author.}

\conflictsofinterest{The authors declare no conflicts of interest.}

\begin{adjustwidth}{-\extralength}{0cm}

\reftitle{References}

\PublishersNote{}
\end{adjustwidth}
\end{document}